\documentclass[aip,jap,reprint,nofootinbib]{revtex4-2}
\usepackage[T1]{fontenc}
\usepackage{graphicx,amsmath,amssymb,bm,booktabs,siunitx}
\usepackage[hidelinks,hypertexnames=false]{hyperref}
\hypersetup{pdftitle={Gate-controlled reversal of directional transmission in ballistic graphene under a uniform magnetic field},pdfauthor={Can Yesilyurt}}
\newcommand{\Ef}{E_{\mathrm F}}
\newcommand{\Vzero}{V_0}
\newcommand{\vF}{v_{\mathrm F}}
\newcommand{\Kp}{K^{\prime}}
\newcommand{\Tfwd}{T^{\rightarrow}}
\newcommand{\Tbwd}{T^{\leftarrow}}
\newcommand{\I}{\mathbb{I}}
\begin{document}

\makeatletter
\let\thebibliography\NAT@thebibliography
\let\endthebibliography\endNAT@thebibliography
\def\@bibsetup#1{\topsep\z@\NATx@bibsetnum{#1}}
\let\auto@bib\@empty
\let\write@bibliographystyle\@empty
\makeatother
\title{Gate-controlled reversal of directional transmission in ballistic graphene under a uniform magnetic field}
\author{Can Yesilyurt}
\email{cyesil@nanorescenter.com}
\affiliation{Nanoelectronics Research Center, Istanbul, Turkey}

\begin{abstract}
We show that a triangular gate can reverse the preferred direction of transmission in a ballistic graphene channel at a fixed perpendicular magnetic field. We inject an electron beam from either end as a coherent superposition of all transverse modes and calculate the fraction of charge collected at the opposite contact. Transmission differs between the two directions at nearly all gate potentials studied, sometimes by more than a factor of two. The preferred direction reverses several times over the full sweep. We relate this directional contrast to broken time-reversal symmetry and the inversion-asymmetric geometry of the electrostatic barrier. The Lorentz force deflects counterpropagating carriers toward opposite sides of the channel. Because the barrier breaks transverse translational invariance, the two beams encounter different potential profiles.
\end{abstract}
\maketitle

\section{Introduction}
A graphene $p$--$n$ junction can focus a diverging electron beam by negative refraction.\cite{Veselago,Lee,Chen} A perpendicular magnetic field bends the trajectories on either side of the junction.\cite{TMF} In a finite channel, the field can also determine whether carriers reach the interface directly or after reflection from a wall. These two paths generally lead to different angles of incidence and hence different transmission probabilities.

\begin{figure}[t]
\centering
\includegraphics[width=\columnwidth]{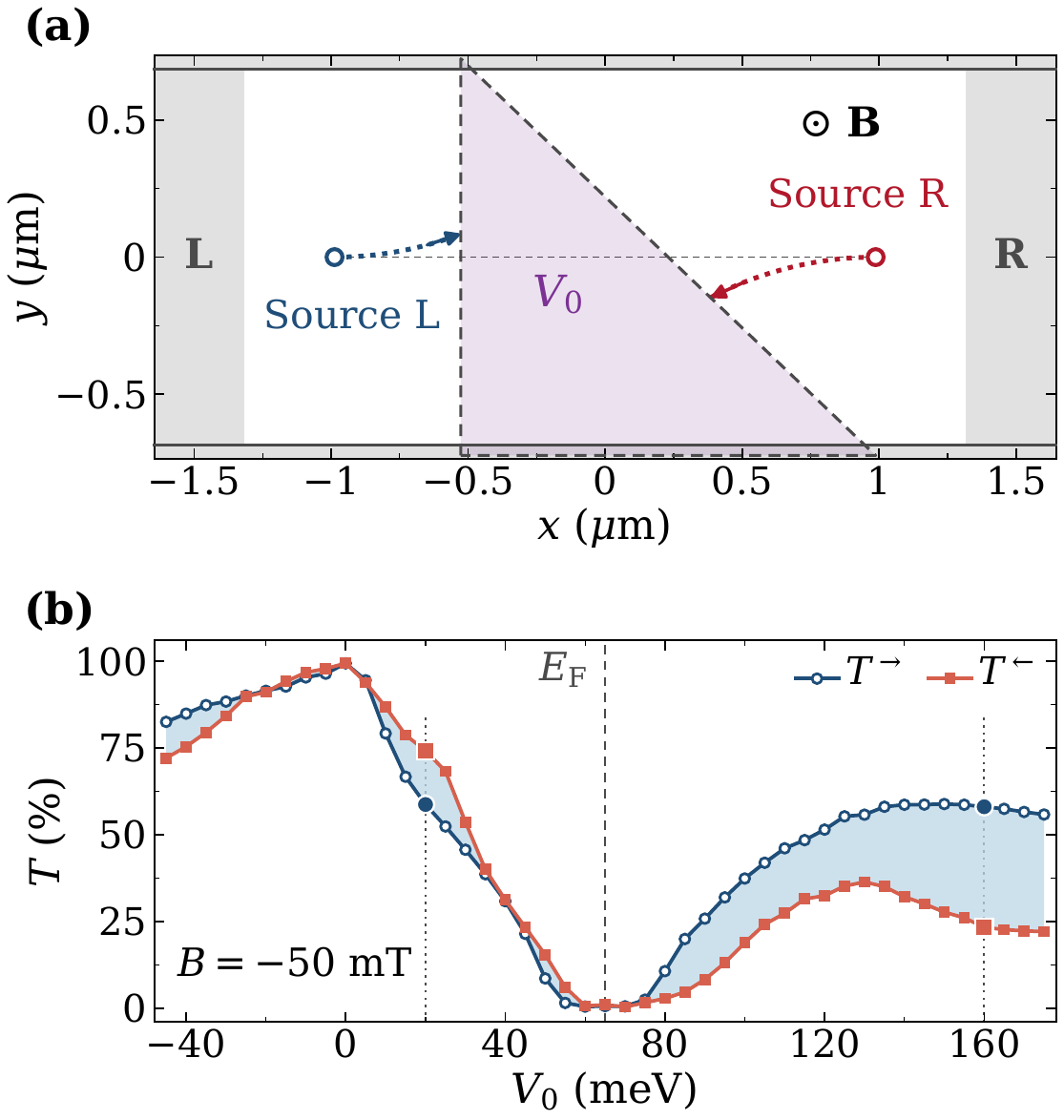}
\caption{\textbf{Triangular gate in a ballistic graphene channel under a uniform perpendicular magnetic field.}
\textbf{(a)} The blue and red arcs follow rays emitted along the axis from the left and right sources, respectively. The grey regions at the ends collect charge. The channel width is \SI{1.37}{\micro\metre} and the inclined face makes an angle of \ang{43.7} with the channel axis.
\textbf{(b)} Transmission from the left (blue circles) and right (orange squares) as a function of the gate potential $\Vzero$. The dashed line marks the incident energy $\Ef=\SI{65}{\milli\electronvolt}$. The dotted lines indicate the two potentials in Fig.~\ref{fig:maps}.}
\label{fig:device}
\end{figure}

The shape of a graphene channel\cite{Geometric} and the geometry of a gate in a straight Dirac channel\cite{JAP} can each favor transmission of a wave packet in one direction. Here we ask whether a single gate can favor either direction at a fixed magnetic field. We consider the triangle in Fig.~\ref{fig:device}\,(a). Its vertical face acts as the entrance for carriers incident from the left and as the exit for those incident from the right.

\begin{figure*}[t]
\centering
\includegraphics[width=15.8cm]{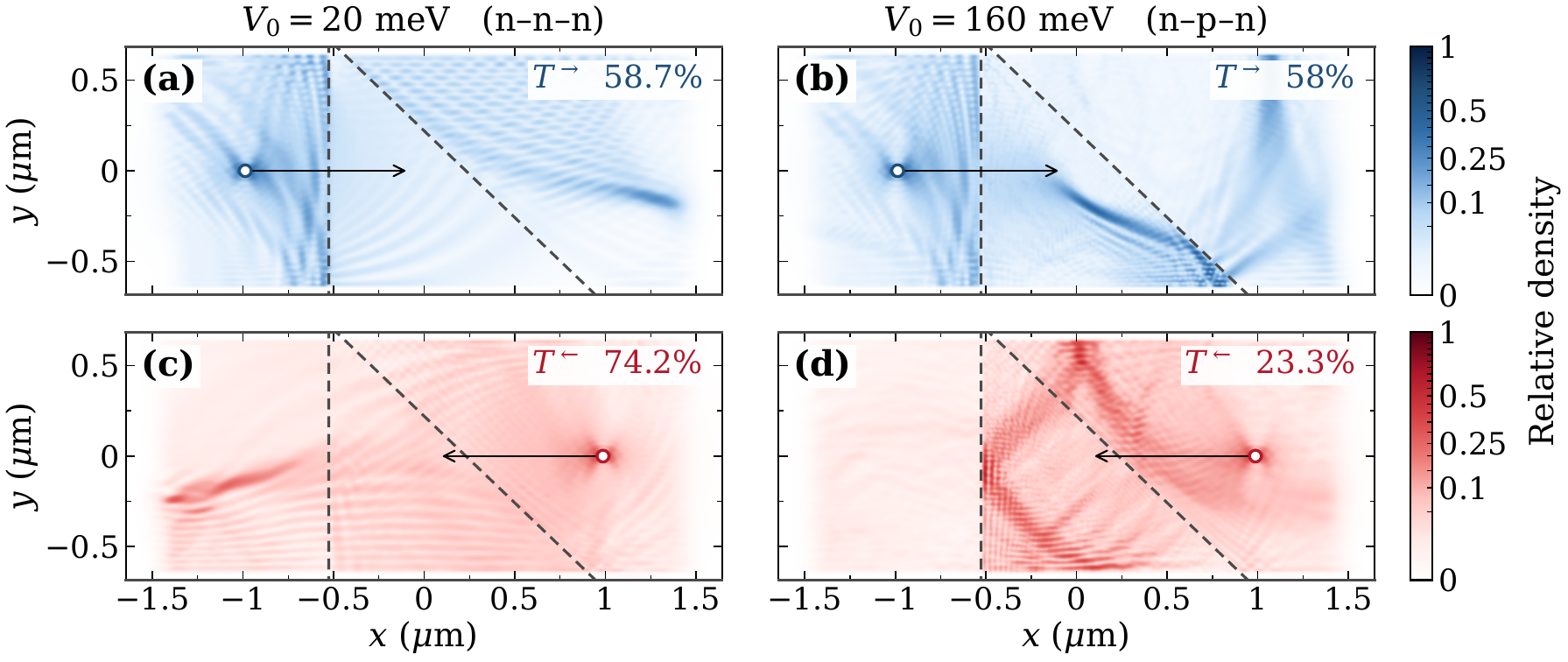}
\caption{\textbf{Propagation in the electron and hole regimes at $B=\SI{-50}{\milli\tesla}$.}
\textbf{(a)} and \textbf{(b)} Injection from the left (blue).
\textbf{(c)} and \textbf{(d)} Injection from the right (red).
Circles mark the packet centers, arrows indicate the injection directions and dashed lines trace the gate. Both color scales give the $K$-valley probability density integrated over the first \SI{7.9}{\pico\second} and divided by the largest value in the four panels. The percentages give the transmission for both valleys after \SI{23.7}{\pico\second}.}
\label{fig:maps}
\end{figure*}

\section{Directional transmission}
\subsection{Channel and incident state}
We describe the two valleys $K$ and $\Kp$ by $\tau=+1$ and $-1$, respectively. The Hamiltonian is
\begin{equation}
 H_\tau=\vF(\sigma_x\pi_x+\tau\sigma_y\pi_y)
       +V(x,y)\I+M(y)\sigma_z ,
 \label{eq:H}
\end{equation}
where $\vF$ is the Fermi velocity, the Pauli matrices act on the sublattices and $\bm\pi=\bm p+e\bm A$ for electrons of charge $-e$. The mass term in Eq.~(\ref{eq:H}) opens a gap at the side walls and confines the carriers to the channel.\cite{Berry} The potential $V(x,y)$ shifts the Dirac point by $\Vzero$ beneath the gate. With $\bm A=By\,\hat{\bm x}$ the magnetic induction is $\bm B=-B\hat{\bm z}$. Thus for $B<0$ an electron moving to the right bends toward the upper wall.

We inject a coherent superposition of Gaussian wave packets from either end. Their phases coincide at the center of the source. For directions $\theta$ equally spaced about the inward channel axis, we take the amplitudes proportional to $\sqrt{\cos\theta}$. This choice assigns equal nominal weight per unit transverse wave vector at injection, since $d k_y=k_{\rm F}\cos\theta\,d\theta$ with $k_{\rm F}=\Ef/(\hbar\vF)$.\cite{Low} Both reflection at a wall and refraction at the inclined face can change $k_y$.

We use a Chebyshev expansion\cite{Tal} to propagate the two valleys independently (supplementary Sec.~\ref{sec:beam}). Let $Q_i^\rightarrow$ and $Q_i^\leftarrow$ denote the charge collected at contact $i=L,R$ for injection from the left and right, respectively, summed over both valleys. We define the transmitted fractions and their difference as
\begin{equation}
\begin{gathered}
 \Tfwd=\frac{Q_R^\rightarrow}{Q_L^\rightarrow+Q_R^\rightarrow},
 \qquad\Tbwd=\frac{Q_L^\leftarrow}{Q_L^\leftarrow+Q_R^\leftarrow},\\
 D=\Tfwd-\Tbwd .
\end{gathered}
\label{eq:D}
\end{equation}
We express $D$ in percentage points (pp). By Eq.~(\ref{eq:D}), $D>0$ favors transmission from the left.

\begin{figure*}[t]
\centering
\includegraphics[width=15.8cm]{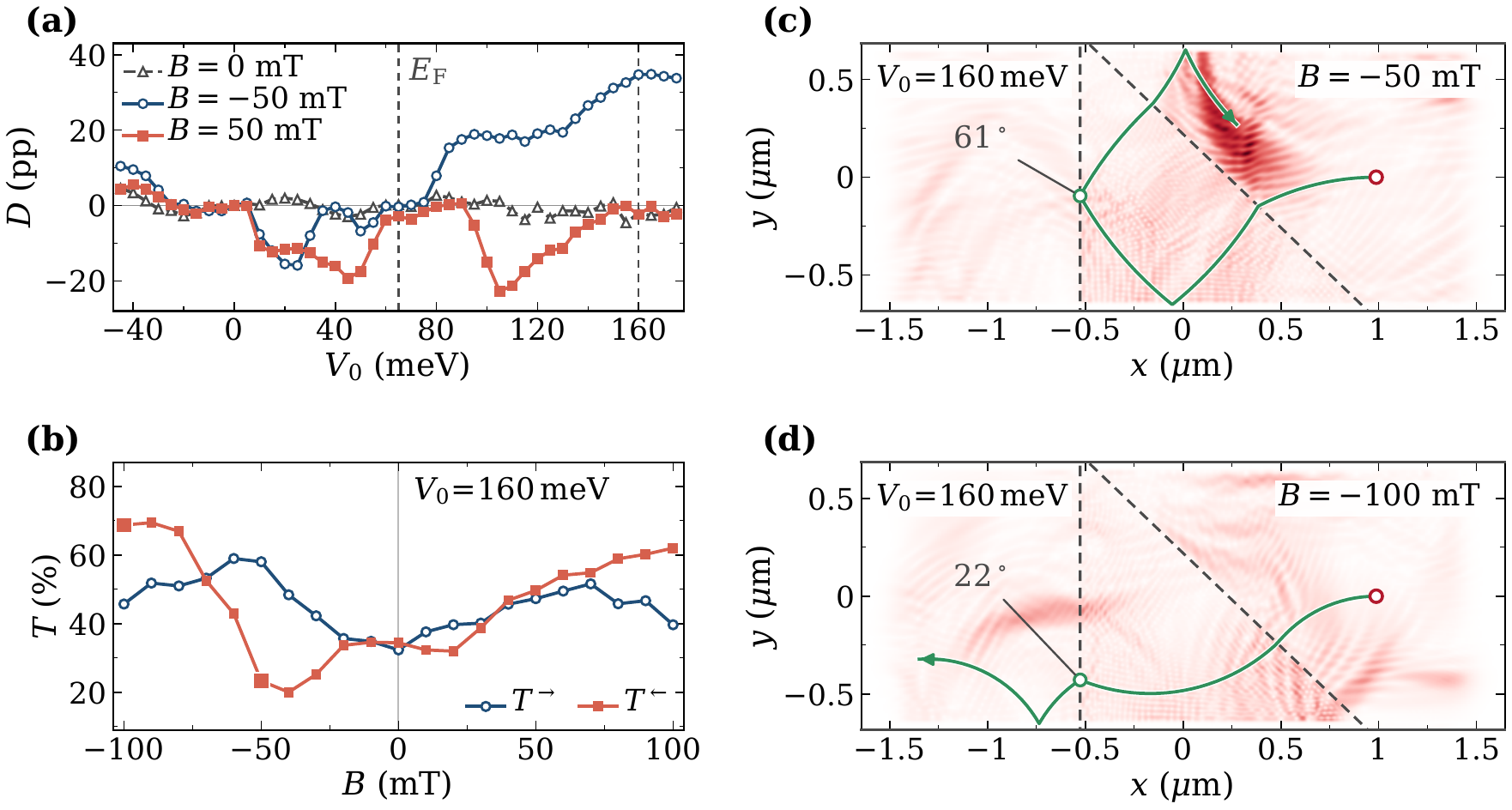}
\caption{\textbf{Field dependence of the transmission and the angle of incidence at the vertical face.}
\textbf{(a)} Directional difference at zero field and opposite field polarities. The dashed vertical lines mark $\Vzero=\Ef$ and the gate potential used in \textbf{(b)}--\textbf{(d)}.
\textbf{(b)} Transmission in each direction for $\Vzero=\SI{160}{\milli\electronvolt}$.
\textbf{(c)} and \textbf{(d)} The enlarged squares in \textbf{(b)} identify the two fields shown. Both panels show the $K$-valley probability density in red for injection from the right at \SI{3.42}{\pico\second}, with the same normalization. The green curves follow rays emitted along the axis. Angles are measured from the normal to the vertical face.}
\label{fig:field}
\end{figure*}

\subsection{Reversal at fixed magnetic field}
At the field in Fig.~\ref{fig:device}\,(b), the cyclotron radius in the leads is comparable to the channel width. Both transmissions approach unity at $\Vzero=0$ and fall to a minimum near charge neutrality beneath the gate. The ordering of the two transmissions reverses between the potentials marked by dotted lines. We chose these potentials because $\Tfwd$ differs by less than one percentage point between them. The reversal of $D$ is therefore governed by $\Tbwd$ (see supplementary material, Table~\ref{tab:train}).

For incidence from the left, the two gate potentials select different paths. In the $n$--$n$--$n$ junction of Fig.~\ref{fig:maps}\,(a), the Fermi wave number beneath the gate, $k_g=|\Ef-\Vzero|/(\hbar\vF)$, is smaller than $k_{\rm F}$. Conservation of momentum parallel to the vertical face restricts entry to $|\sin\theta_{\rm in}|< k_g/k_{\rm F}$, where $\theta_{\rm in}$ is the local incidence angle. Part of the beam therefore returns to the left lead. In the $n$--$p$--$n$ junction of Fig.~\ref{fig:maps}\,(b), $k_g>k_{\rm F}$. Negative refraction directs the beam toward the lower end of the inclined face.

For injection from the right, the beam emerges into the left lead in Fig.~\ref{fig:maps}\,(c). In Fig.~\ref{fig:maps}\,(d) the density extends along the lower wall and the vertical face, with a pronounced outgoing beam in the right lead. Carriers can return to the right either by reflection at the inclined face or after propagation inside the gate. We distinguish these paths by tracing cyclotron arcs with the reflection probability of a sharp Dirac step at each interface.\cite{Allain} Returns after entry account for \SI{93}{\percent} of the reduction in $\Tbwd$ in the ray calculation (see supplementary material, Table~\ref{tab:paths}).

\subsection{Magnetic control of the exit angle}
At zero field the two transmissions remain close over the applied potential range [Fig.~\ref{fig:field}\,(a)]. At the lower potential in Fig.~\ref{fig:maps}, both field polarities favor transmission from the right. At $\Vzero=\SI{105}{\milli\electronvolt}$, reversing the field changes the sign of $D$, primarily through the change in $\Tbwd$ (see supplementary material, Table~\ref{tab:train}).

Increasing the magnitude of a negative field also reverses the preferred direction [Fig.~\ref{fig:field}\,(b)]. Consider a ray entering the gate from the right. Conversion from an electron to a hole reverses the sense of rotation. The orbital radius $r_g$ and the critical angle $\theta_c$ for transmission into the left lead are
\begin{equation}
 r_g=\frac{\hbar k_g}{e|B|},\qquad
 \theta_c=\arcsin\!\left(\frac{k_{\rm F}}{k_g}\right)
 \quad (k_g>k_{\rm F}).
 \label{eq:escape}
\end{equation}
At fixed $\Vzero$, the field changes $r_g$ while $\theta_c$ remains fixed. For the potential in Fig.~\ref{fig:field}\,(b), Eq.~(\ref{eq:escape}) gives $\theta_c=\ang{43.2}$.

At the weaker field the axial ray reflects from the lower wall and reaches the vertical face above $\theta_c$. Total internal reflection redirects it toward the inclined face, through which it returns to the right lead [Fig.~\ref{fig:field}\,(c)]. Doubling the field strength halves $r_g$. The ray now turns before reaching the wall and strikes the vertical face below $\theta_c$, allowing transmission to the left [Fig.~\ref{fig:field}\,(d)]. For the full beam, the ray model predicts the preferred direction at every potential and field where the wave calculation gives $|D|\geq 3$~pp (supplementary Sec.~\ref{sec:ray}).

\begin{figure}[tbp]
\centering
\includegraphics[width=\columnwidth]{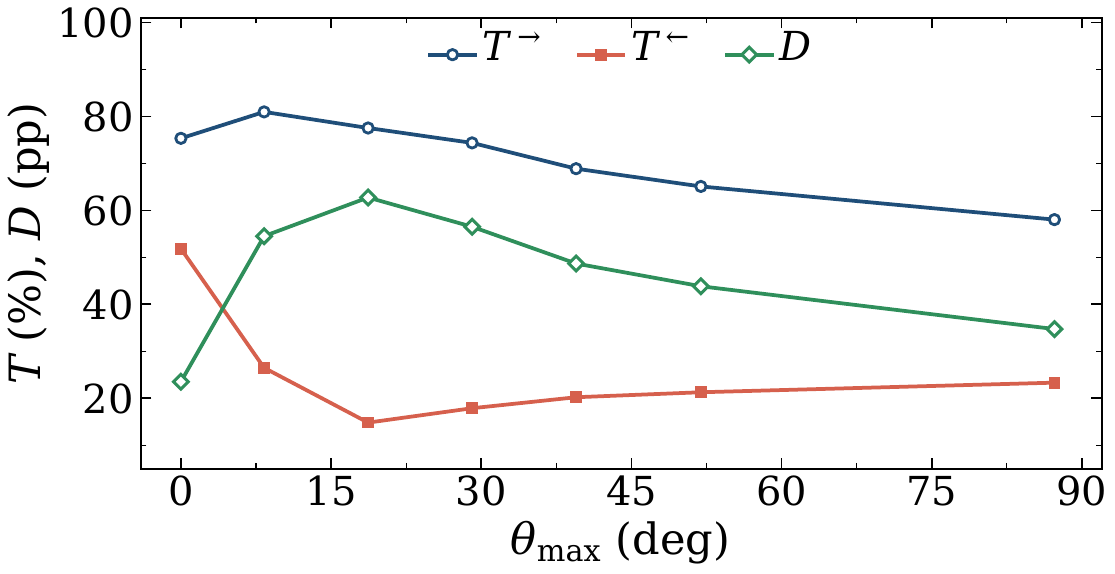}
\caption{\textbf{Directional contrast for different angular cutoffs.}
The largest absolute angle $\theta_{\max}$ of the incident components varies from zero for a single axial packet to the full angular range of the source. The points give the calculated transmissions and their difference at $\Vzero=\SI{160}{\milli\electronvolt}$ and $B=\SI{-50}{\milli\tesla}$.}
\label{fig:angle}
\end{figure}

\subsection{Angular distribution at the source}
Phase-coherent propagation over micrometer distances has been observed in graphene.\cite{Rickhaus} Collimating contacts provide experimental control over the incident angular distribution.\cite{Barnard,Bhandari} We vary the angular weights while keeping the source positions, relative phases and injected charge fixed.

As we narrow the angular range in Fig.~\ref{fig:angle}, $\Tfwd$ initially increases and $\Tbwd$ decreases. The contrast peaks at a finite angular width. At the next narrower cutoff, $\Tbwd$ increases more rapidly than $\Tfwd$. The two-aperture profile of Barnard \textit{et al.}\cite{Barnard} and the sharp cutoff giving the largest $D$ retain the same incident directions. The additional weight near the axis in the two-aperture profile increases $\Tfwd$ with little change in $\Tbwd$ (see supplementary material, Table~\ref{tab:angular}). These fractions refer to charge injected into the channel, after angular selection.

\section{Discussion}
The two gate interfaces play different roles because their normals make different angles with the channel axis. We test the effect of their relative orientation with a parallelogram whose two faces are parallel to the inclined face of the triangle. A rotation by $\pi$ then interchanges the sources and preserves both the gate and the field. The transmissions coincide to within $0.002$~pp for this geometry and for a rectangular gate (see supplementary material, Fig.~\ref{fig:controls}).

We isolate the contribution of interference to the contrast in Fig.~\ref{fig:maps}\,(b) and (d) by propagating each angular component separately. Summing the weighted charges in this case gives about one eighth of the coherent contrast (supplementary Sec.~\ref{sec:angles}). Repeated coherent injection preserves the preferred direction at each potential and field studied for a pulse train (supplementary Sec.~\ref{sec:controls}).

At a given energy and field, unitarity of the two-terminal scattering matrix equates the transmissions summed over all incoming channels from either side.\cite{Buttiker,Beenakker} For the gate and field of Fig.~\ref{fig:maps}\,(d), the mean transmissions obtained by injecting the lead eigenmodes separately differ by $0.024$~pp (supplementary Sec.~\ref{sec:controls}). To measure the directional response of the prepared beam, one could alternate injection from the two fixed sources and compare the fractions of charge collected at the opposite ends as the gate potential varies.

\section*{Supplementary Material}
The supplementary material details the incident state and charge collection (Table~\ref{tab:accuracy}), symmetry and lead-channel calculations, pulse trains, semiclassical trajectories and angular distributions.

\begin{acknowledgments}
This work was funded by the Nanoelectronics Research Center, Istanbul, Turkey.
\end{acknowledgments}
\section*{Data and code availability}
The data supporting the findings of this study and the version of the Dirac2D simulation code used in this work are available from the corresponding author upon reasonable request.

\begingroup
\setlength{\bibsep}{3pt plus 1pt minus 0.5pt}
\renewcommand{\refname}{References}

\endgroup

\onecolumngrid
\clearpage
\setcounter{section}{0}
\setcounter{subsection}{0}
\setcounter{equation}{0}
\setcounter{figure}{0}
\setcounter{table}{0}
\renewcommand{\thesection}{S-\arabic{section}}
\renewcommand{\theequation}{S-\arabic{equation}}
\renewcommand{\thefigure}{S-\arabic{figure}}
\renewcommand{\thetable}{S-\arabic{table}}
\emergencystretch=1.6em
\setlength{\intextsep}{8pt plus 2pt minus 1pt}
\setlength{\textfloatsep}{10pt plus 2pt minus 2pt}

\pdfbookmark[0]{Supplementary material}{supplement}
\begingroup
\raggedright
{\Large\sffamily\bfseries Supplementary material for\\
Gate-controlled reversal of directional transmission\\
in ballistic graphene under a uniform magnetic field\par}
\smallskip
\hspace*{.5in}{\sffamily Can Yesilyurt}\par
\hspace*{.5in}{\itshape Nanoelectronics Research Center, Istanbul, Turkey}\par
\hspace*{.5in}{\small\href{mailto:cyesil@nanorescenter.com}{cyesil@nanorescenter.com}}\par
\endgroup
\medskip

\section{Incident state and charge collection}\label{sec:beam}
\textbf{Channel and gate.}
For valleys $K$ and $\Kp$ we use $\tau=+1$ and $-1$, respectively. We take $\vF=\SI{1e6}{\metre\per\second}$ and $\Ef=\SI{65}{\milli\electronvolt}$. The channel walls lie at $y=\pm\SI{684.5}{\nano\metre}$. Within a distance $w_m=\SI{65.82}{\nano\metre}$ of either wall the mass decreases into the channel as $M(y)=\SI{500}{\milli\electronvolt}\cos^2[\pi d/(2w_m)]$, where $d$ is the inward distance from the wall. The channel interior is gapless. The gate vertices are $(-526.56,\pm724.02)$ and $(987.3,-724.02)$ in \si{\nano\metre}. At fixed $y$, logistic profiles smooth both ends of the gated interval over a \SI{5}{\percent} to \SI{95}{\percent} transition width of \SI{13.16}{\nano\metre} along $x$.

\textbf{Coherent injection.}
The packet centers are $\bm r_s=(\mp\SI{987.3}{\nano\metre},0)$ for injection from the left and right, respectively. We write $(X,Y)=\bm r-\bm r_s$ and take $\sigma=\SI{197.46}{\nano\metre}$ for the spatial standard deviation of each Gaussian probability density. With $k_{\rm F}=\Ef/(\hbar\vF)$, the central angles are $\theta_j=j/(\sqrt{2}\sigma k_{\rm F})$ for $j=-42,\ldots,42$. Their directions relative to $+x$ are $\phi_j=\theta_j$ for injection from the left and $\phi_j=\pi-\theta_j$ for injection from the right. In valley $\tau$ we prepare
\begin{equation}
 \Psi_\tau(\bm r,0)=\mathcal N_\tau
 e^{-(X^2+Y^2)/(4\sigma^2)}
 \sum_j\sqrt{w_j}\,e^{iS_{\tau j}}
 \frac{1}{\sqrt{2}}\begin{pmatrix}1\\ e^{i\tau\varphi_{\tau j}}\end{pmatrix},
 \qquad w_j=\cos\theta_j\,F(\theta_j).
 \label{eq:spinor}
\end{equation}
The normalization in Eq.~(\ref{eq:spinor}) assigns half the injected charge to each valley. We take $F=1$ for the full beam and specify the angular filters in Sec.~\ref{sec:angles}.

For a perpendicular field we set $b=eB/\hbar$, $c=\cos\phi_j$, $s=\sin\phi_j$, $\xi=cX+sY$ and $\kappa_\tau=k_{\rm F}+\tau b/(2k_{\rm F})$. We restrict $u=b\xi/\kappa_\tau$ to the interval $[-1,1]$ in the Gaussian tails. In the gauge $\bm A=By\,\hat{\bm x}$ the orbital and pseudospin phases are
\begin{equation}
 S_{\tau j}=\frac{\kappa_\tau^2}{2b}
 \left(u\sqrt{1-u^2}+\arcsin u\right)
 +b\left[\frac{cs}{2}(X^2-Y^2)-c^2XY\right],
 \qquad \varphi_{\tau j}=\phi_j-\arcsin u .
 \label{eq:phase}
\end{equation}
Equation~(\ref{eq:phase}) sets the local propagation direction along the cyclotron orbit. At zero field it gives $S_{\tau j}=k_{\rm F}\xi$ and $\varphi_{\tau j}=\phi_j$.

\textbf{Time evolution.}
We evaluate spatial derivatives in Fourier space on a $\SI{3.291}{\micro\metre}\times\SI{1.975}{\micro\metre}$ domain with a spacing of \SI{6.86}{\nano\metre} in both directions. We use a Chebyshev expansion\cite{SI-Tal} for propagation over intervals $\Delta t=\SI{13.164}{\femto\second}$. An absorbing layer of width $w_a=\SI{329.1}{\nano\metre}$ at each end attenuates the amplitude at distance $d_a$ from the outer edge by the factor $[1-0.01\cos^2(\pi d_a/2w_a)]^{\Delta t/(\SI{0.26328}{\femto\second})}$. We integrate the probability absorbed at each end before combining the valleys. Over the gate and field range of Sec.~\ref{sec:ray}, the contacts collect at least \SI{97.38}{\percent} of the incident charge. The largest change in either transmission over the final third of the propagation is $1.67$~pp. Table~\ref{tab:accuracy} gives the corresponding contrasts at selected potentials.

\begin{table}[h]
\caption{\textbf{Collected charge and directional contrast.}
$Q^{\rightarrow}$ and $Q^{\leftarrow}$ give the total percentage of injected charge collected at both ends for the respective incident beams. The valley contrasts $D_K$ and $D_{\Kp}$ refer to the final time. The last two columns give the combined contrast at the indicated times. All contrasts are in percentage points (pp).}
\label{tab:accuracy}
\centering
\begin{tabular*}{.96\linewidth}{@{\extracolsep{\fill}}rrrrrrrr@{}}
\toprule
$\Vzero$ (\si{\milli\electronvolt}) & $B$ (\si{\milli\tesla}) & $Q^\rightarrow$ & $Q^\leftarrow$ & $D_K$ & $D_{\Kp}$ & $D(\SI{15.8}{\pico\second})$ & $D(\SI{23.7}{\pico\second})$\\
\midrule
20 & $-50$ & $99.87$ & $99.99$ & $-15.46$ & $-15.57$ & $-15.48$ & $-15.52$ \\
25 & $-50$ & $99.87$ & $99.99$ & $-16.02$ & $-15.76$ & $-15.86$ & $-15.89$ \\
160 & $-50$ & $99.88$ & $99.99$ & $+34.91$ & $+34.53$ & $+34.76$ & $+34.72$ \\
165 & $-50$ & $99.88$ & $99.99$ & $+35.63$ & $+33.97$ & $+34.85$ & $+34.8$ \\
160 & $-100$ & $99.98$ & $99.99$ & $-21.86$ & $-24.18$ & $-23.16$ & $-23.02$ \\
105 & $+50$ & $99.87$ & $99.99$ & $-21.85$ & $-23.76$ & $-22.76$ & $-22.8$ \\
\bottomrule
\end{tabular*}
\end{table}

\clearpage
\section{Gate symmetry, lead channels and repeated injection}\label{sec:controls}
\begin{figure}[h]
\centering
\includegraphics[width=15.2cm]{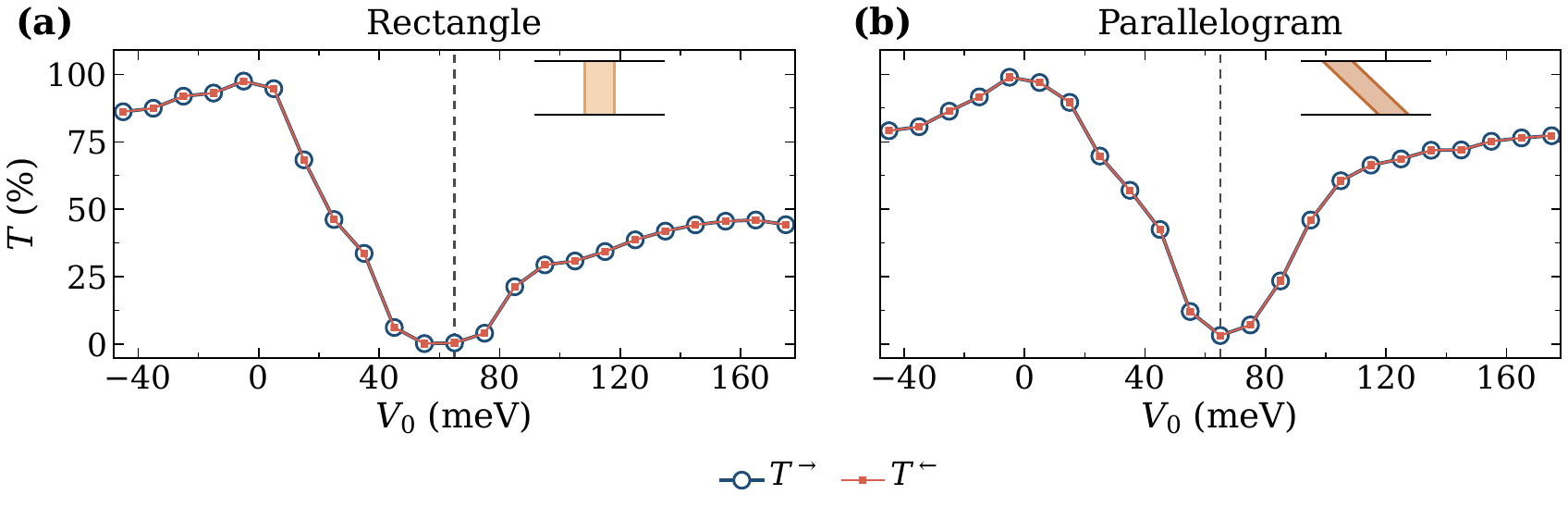}
\caption{\textbf{Transmission through gates with twofold rotational symmetry at $B=\SI{+50}{\milli\tesla}$.}
\textbf{(a)} Rectangle centered at $x=0$.
\textbf{(b)} Parallelogram centered at $x=-(23/22)y$. The gated length along $x$ is \SI{756.93}{\nano\metre} for both geometries. The insets show the gates between the channel walls. Dashed lines mark $\Vzero=\Ef$.}
\label{fig:controls}
\end{figure}

\textbf{Twofold rotation.}
The rotation $(\mathcal C_2\psi)(\bm r)=\sigma_z\psi(-\bm r)$ reverses both in-plane components of $\bm\pi$ and both in-plane Pauli matrices. It preserves the perpendicular field and the even mass profile $M(y)$. Hence $\mathcal C_2$ commutes with $H_\tau$ in each valley when $V(-\bm r)=V(\bm r)$. For symmetric angular weights, the rotation maps component $j$ of the left source onto component $-j$ of the right source in Eq.~(\ref{eq:spinor}). Interchanging the two contacts gives $\Tfwd=\Tbwd$. The largest numerical difference for either gate in Fig.~\ref{fig:controls} is $0.0017$~pp.

\textbf{Transmission summed over lead channels.}
Let $r$ and $t$ denote the reflection and transmission matrices for injection from the left and $t'$ the transmission matrix for injection from the right. For $N_L$ propagating channels in the left lead, unitarity of the scattering matrix at fixed energy and field gives\cite{SI-Buttiker}
\begin{equation}
 \mathrm{Tr}\,t^\dagger t
 =N_L-\mathrm{Tr}\,r^\dagger r
 =N_L-\mathrm{Tr}\,rr^\dagger
 =\mathrm{Tr}\,t't'^\dagger .
 \label{eq:trace}
\end{equation}
Equation~(\ref{eq:trace}) constrains the sum over flux-normalized channels. For a particular normalized incident state $\bm a$, the transmission $\bm a^\dagger t^\dagger t\bm a$ depends on the amplitudes and relative phases of its components.

We determine the incoming eigenmodes at longitudinal wave number $q$ from
\begin{equation}
 H_\tau(q)=\hbar\vF\left[\sigma_x(q+by)-i\tau\sigma_y\partial_y\right]+M(y)\sigma_z .
 \label{eq:lead}
\end{equation}
For each branch $E_n(q)$ of Eq.~(\ref{eq:lead}) we use $v_n=\hbar^{-1}\partial_q E_n$ to convert the energy distribution $g(E)$ into a distribution in $q$. We choose a Gaussian centered at $\Ef$ with standard deviation \SI{1.67}{\milli\electronvolt}. The amplitude is proportional to $\sqrt{g(E_n)\hbar |v_n|}\,f(v_n)$, where $f=3z^2-2z^3$ suppresses slow modes. Here $z=(|v_n|-\SI{4.8e4}{\metre\per\second})/(\SI{6.4e4}{\metre\per\second})$ is restricted to $[0,1]$.

At $\Vzero=\SI{160}{\milli\electronvolt}$ and $B=\SI{-50}{\milli\tesla}$ we propagate 41 incoming branches per valley and direction separately in a domain extended to \SI{5.266}{\micro\metre} along $x$. Averaging over both valleys with branch weights $\int g(E_n)\hbar|v_n|f^2\,dq$ gives \SI{48.202}{\percent} for injection from the left and \SI{48.178}{\percent} from the right.

\textbf{Repeated injection.}
We compare one pulse with a train of 25 identical pulses separated by $\delta t=\SI{0.26328}{\pico\second}$. Each successive pulse acquires a phase $-\Ef\delta t/\hbar$ relative to the preceding one. We collect charge for \SI{30.28}{\pico\second} from the first injection (Table~\ref{tab:train}).

\begin{table}[h]
\centering
\caption{\textbf{Transmission and directional contrast for a single pulse and a coherent pulse train.} The two groups of columns give the transmitted fractions in percent and $D$ in percentage points.}
\label{tab:train}
\begin{tabular*}{.94\linewidth}{@{\extracolsep{\fill}}rrrrrrrr@{}}
\toprule
& & \multicolumn{3}{c}{Single pulse} & \multicolumn{3}{c}{Pulse train}\\
\cmidrule(lr){3-5}\cmidrule(lr){6-8}
$\Vzero$ (\si{\milli\electronvolt}) & $B$ (\si{\milli\tesla}) & $\Tfwd$ & $\Tbwd$ & $D$ & $\Tfwd$ & $\Tbwd$ & $D$\\
\midrule
20 & $-50$ & $58.68$ & $74.2$ & $-15.52$ & $60.98$ & $77.41$ & $-16.44$ \\
20 & $+50$ & $59.86$ & $71.43$ & $-11.57$ & $62.61$ & $75.64$ & $-13.03$ \\
105 & $-50$ & $41.9$ & $24.14$ & $+17.76$ & $42.98$ & $22.75$ & $+20.23$ \\
105 & $+50$ & $38.21$ & $61.02$ & $-22.8$ & $37.89$ & $60.77$ & $-22.88$ \\
160 & $-50$ & $58.03$ & $23.31$ & $+34.72$ & $60.39$ & $21.2$ & $+39.19$ \\
160 & $+50$ & $47.28$ & $49.68$ & $-2.4$ & $45.64$ & $47.45$ & $-1.81$ \\
\bottomrule
\end{tabular*}
\end{table}

\clearpage
\section{Field dependence and semiclassical trajectories}\label{sec:ray}
\begin{figure}[h]
\centering
\includegraphics[width=14.9cm]{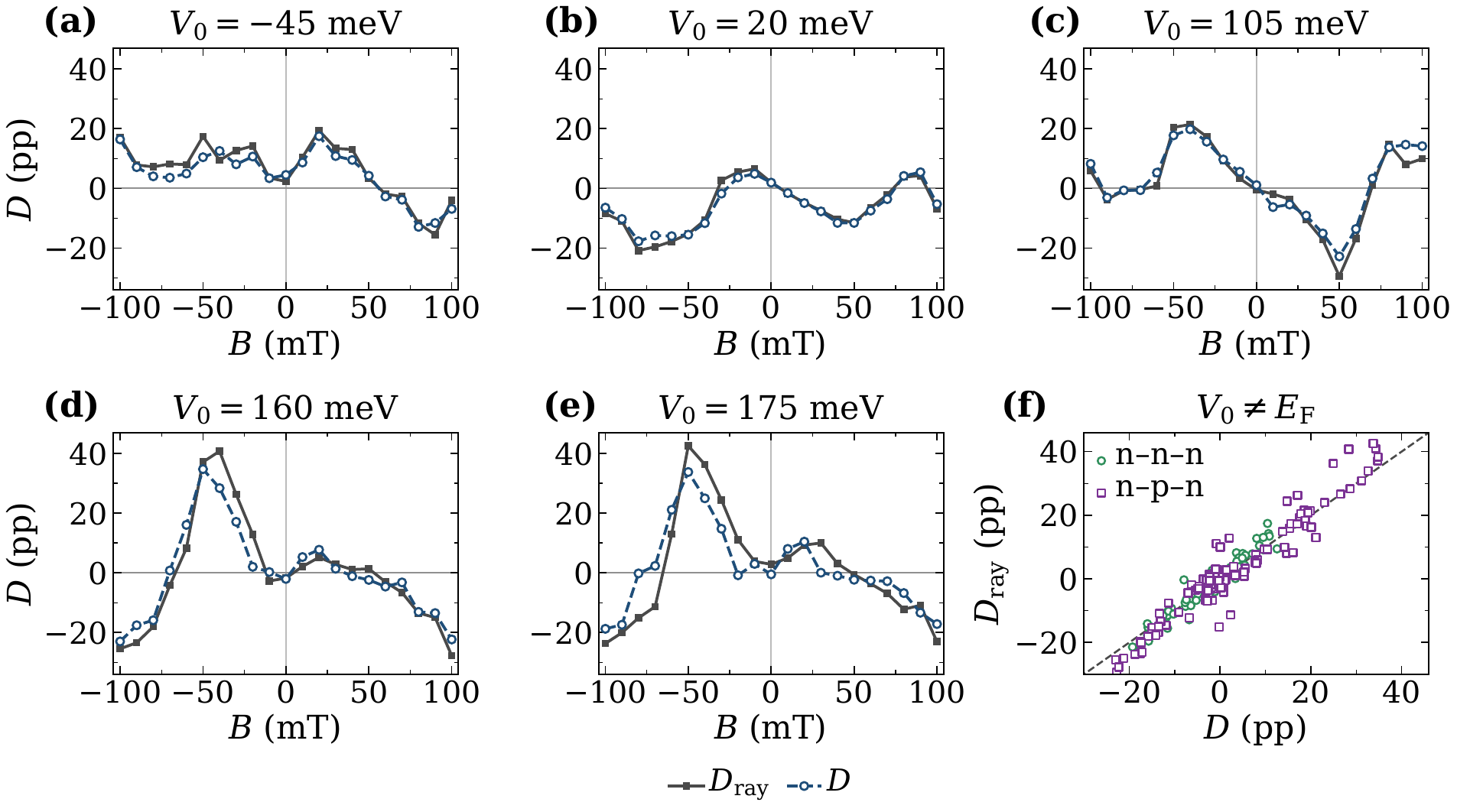}
\caption{\textbf{Directional contrast from wave packets and semiclassical trajectories.}
\textbf{(a)}--\textbf{(e)} Field dependence for the indicated gate potentials. Blue circles give the wave-packet results and grey squares give the ray results.
\textbf{(f)} Comparison at each distinct potential and field for $\Vzero\ne\Ef$. The diagonal indicates equality.}
\label{fig:fields}
\end{figure}

We calculate the gate dependence from \SI{-45}{\milli\electronvolt} to \SI{175}{\milli\electronvolt} at intervals of \SI{5}{\milli\electronvolt} for $B=0$ and $\pm\SI{50}{\milli\tesla}$. At negative polarity the minimum and maximum of $D$ among these potentials occur at \SI{25}{\milli\electronvolt} and \SI{165}{\milli\electronvolt}, respectively (Table~\ref{tab:accuracy}). Figure~\ref{fig:fields} compares the field dependence of $D$ with the corresponding ray calculation, $D_{\rm ray}$.

\textbf{Refraction and reflection.}
We sample 241 directions uniformly in $\sin\theta$ over $|\theta|\leq\ang{87}$ and average over 100 trajectories per direction. The lead radius is \SI{1.303}{\micro\metre} at $|B|=\SI{50}{\milli\tesla}$ and scales as $1/|B|$. In the gate the radius changes by a factor $|\Ef-\Vzero|/\Ef$ and the curvature reverses for holes. At zero field we use straight paths. Specular reflection occurs halfway across the mass profile at $y=\pm\SI{651.6}{\nano\metre}$.

For signed incidence and refraction angles $\alpha$ and $\beta$ relative to the interface normal, conservation of tangential momentum and matching of the Dirac spinors at a potential step from $V_1$ to $V_2$ give\cite{SI-Allain}
\begin{equation}
 (\Ef-V_1)\sin\alpha=(\Ef-V_2)\sin\beta,\qquad
 R_{\rm step}=\frac{1-\cos(\alpha-\beta)}{1+\cos(\alpha+\beta)} .
 \label{eq:step}
\end{equation}
We use the reflection probability $R_{\rm step}$ in Eq.~(\ref{eq:step}) for real $\beta$ and total reflection otherwise. The axial rays in Fig.~\ref{fig:field} of the main text follow the transmitted branch whenever it exists.

\begin{table}[h]
\centering
\caption{\textbf{Paths of rays injected from the right at $B=\SI{-50}{\milli\tesla}$.} The fractions are percentages of all incident rays. Entry denotes the first crossing of the inclined face into the gate.}
\label{tab:paths}
\begin{tabular*}{.93\linewidth}{@{\extracolsep{\fill}}rrrr@{}}
\toprule
$\Vzero$ (\si{\milli\electronvolt}) & Transmission & Return before entry & Return after entry\\
\midrule
20 & $75.3$ & $6.7$ & $18$ \\
160 & $29.09$ & $10.06$ & $60.85$ \\
\bottomrule
\end{tabular*}
\end{table}

\textbf{Collection and comparison.}
Transmission requires a final position beyond $|x|=\SI{1.3}{\micro\metre}$ on the opposite side within a path length of \SI{14}{\micro\metre}. All rays in Table~\ref{tab:paths} reach a contact. The largest unresolved fraction is \SI{12.23}{\percent} for right incidence at $\Vzero=\SI{-45}{\milli\electronvolt}$ and $B=\SI{-100}{\milli\tesla}$. Normalizing to all incident rays gives a root-mean-square difference of $3.53$~pp in Fig.~\ref{fig:fields}\,(f). Normalizing to collected rays gives $3.57$~pp and preserves the sign agreement for $|D|\geq3$~pp.

\clearpage
\section{Angular selection and interference}\label{sec:angles}
\setlength{\intextsep}{5pt plus 1pt minus 1pt}
\setlength{\abovedisplayskip}{5pt plus 1pt minus 1pt}
\setlength{\belowdisplayskip}{5pt plus 1pt minus 1pt}
A sharp cutoff retains angles within a symmetric interval about the axis. We denote the largest retained $|\theta_j|$ by $\theta_{\max}$. The $\pm\ang{54}$ and $\pm\ang{9}$ cutoffs follow Bhandari \textit{et al.}\cite{SI-Bhandari} For two apertures of width $w$ and separation $\ell$, we use the emission profile of Barnard \textit{et al.}\cite{SI-Barnard}
\begin{equation}
 F(\theta)=\max\!\left(0,1-\frac{\ell}{w}|\tan\theta|\right),
 \qquad w=\SI{300}{\nano\metre},\qquad \ell=\SI{850}{\nano\metre}.
 \label{eq:pinhole}
\end{equation}
We normalize Eq.~(\ref{eq:spinor}) to fixed charge after applying Eq.~(\ref{eq:pinhole}) or the smooth filters $F(\theta)=\cos^{p-1}\theta$.

\begin{figure}[h]
\centering
\includegraphics[width=14.3cm]{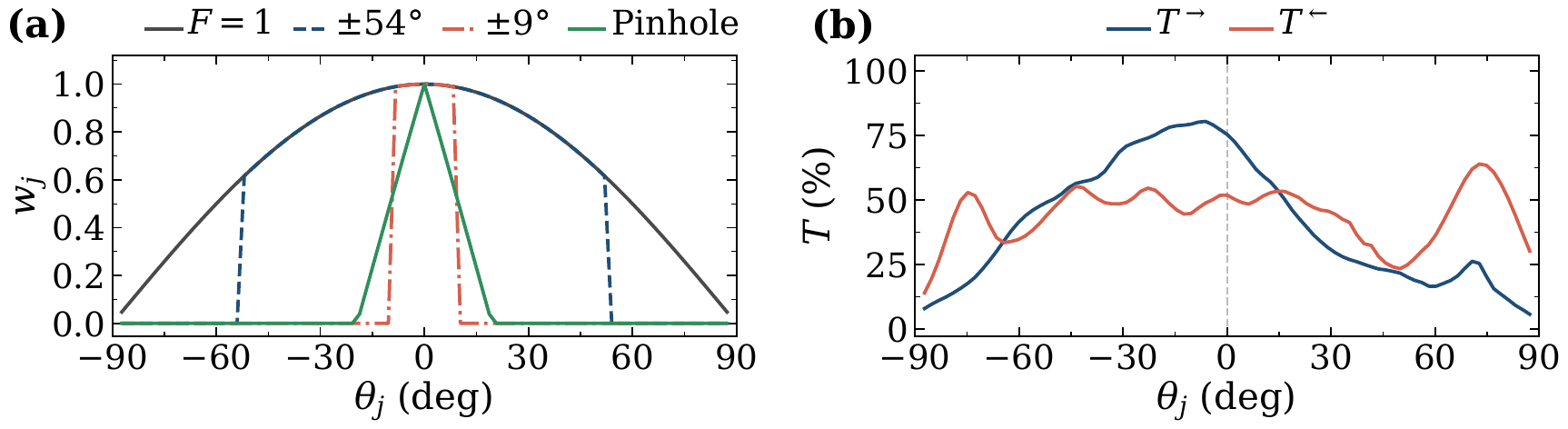}
\caption{\textbf{Angular weights and transmission of individual Gaussian packets.}
\textbf{(a)} Relative weights for four incident distributions.
\textbf{(b)} Individual transmissions at $\Vzero=\SI{160}{\milli\electronvolt}$ and $B=\SI{-50}{\milli\tesla}$. Positive angles correspond to initial motion toward the upper wall for both sources.}
\label{fig:angles}
\end{figure}

\textbf{Separate propagation of angular components.}
For each packet in Fig.~\ref{fig:angles}\,(b), let $Q_{{\rm far},j}$ and $Q_{{\rm tot},j}$ be the charges collected at the opposite end and at both ends, respectively, summed over valleys. Adding charges from separate injections gives
\begin{equation}
 T_{\rm sep}=\frac{\sum_j w_j Q_{{\rm far},j}}{\sum_j w_j Q_{{\rm tot},j}} .
 \label{eq:separate}
\end{equation}
Equation~(\ref{eq:separate}) removes interference between the overlapping Gaussian packets of Sec.~\ref{sec:beam}. These components differ from the orthogonal lead modes of Sec.~\ref{sec:controls}. For the full beam, adding the complex amplitudes at each contact position and time before evaluating the charge recovers the coherent $D$ within $\num{1e-5}$~pp.

\begin{table}[h]
\caption{\textbf{Incident distributions at the potential and field of Fig.~\ref{fig:angles}.} $N$ counts components per valley. Transmissions are in percent and contrasts in pp. $D_{\rm fine}$ uses $\Delta t=\SI{3.291}{\femto\second}$ where shown. $D_{\rm sep}$ uses separate injections.}
\label{tab:angular}
\centering
\begin{tabular*}{.95\linewidth}{@{\extracolsep{\fill}}lrrrrrrr@{}}
\toprule
Profile & $N$ & $\theta_{\max}$ (\si{\degree}) & $\Tfwd$ & $\Tbwd$ & $D$ & $D_{\rm fine}$ & $D_{\rm sep}$\\
\midrule
$F=1$ & 85 & $87.26$ & $58.03$ & $23.31$ & $34.72$ & $34.7$ & $4.13$ \\
Cutoff $\pm\ang{54}$ & 51 & $51.94$ & $65.09$ & $21.26$ & $43.83$ & $43.8$ & $9.28$ \\
Cutoff $\pm\ang{40}$ & 39 & $39.48$ & $68.87$ & $20.2$ & $48.67$ & $\cdots$ & $11.57$ \\
Cutoff $\pm\ang{30}$ & 29 & $29.09$ & $74.37$ & $17.86$ & $56.51$ & $\cdots$ & $14.97$ \\
Cutoff $\pm\ang{20}$ & 19 & $18.7$ & $77.54$ & $14.8$ & $62.74$ & $62.69$ & $19.82$ \\
Cutoff $\pm\ang{9}$ & 9 & $8.31$ & $80.97$ & $26.46$ & $54.51$ & $54.46$ & $23.88$ \\
Two apertures & 19 & $18.7$ & $79.9$ & $14.67$ & $65.23$ & $65.17$ & $22.44$ \\
$\cos^{2}\theta_j$ & 85 & $87.26$ & $63.07$ & $20.81$ & $42.25$ & $\cdots$ & $7.94$ \\
$\cos^{4}\theta_j$ & 85 & $87.26$ & $68.38$ & $18.63$ & $49.75$ & $\cdots$ & $11.62$ \\
$\cos^{10}\theta_j$ & 85 & $87.26$ & $74.49$ & $15.46$ & $59.04$ & $\cdots$ & $16.16$ \\
Axial packet & 1 & $0$ & $75.34$ & $51.84$ & $23.5$ & $23.48$ & $23.5$ \\
\bottomrule
\end{tabular*}
\end{table}

\textbf{Spatial extent and convergence.}
For injection from the left in $K$, the initial transverse rms width is \SI{113}{\nano\metre} for the full beam, \SI{80}{\nano\metre} for the $\pm\ang{9}$ cutoff and \SI{52}{\nano\metre} for two apertures. At fixed propagation time and absorption rate, reducing $\Delta t$ by a factor of four changes $D$ by less than $0.057$~pp (Table~\ref{tab:angular}).

\renewcommand{\refname}{Supplementary references}
\renewcommand{\bibsection}{%
  \par\addvspace{7pt}%
  \pdfbookmark[1]{Supplementary references}{supprefs}%
  \noindent{\small\sffamily\bfseries\MakeUppercase{\refname}}\par\nobreak\smallskip}

\end{document}